\documentclass{iopjournal}
\usepackage{citesort}
\usepackage{cite}
\usepackage{amssymb}
\usepackage{textcomp,libertine}
\usepackage{color}
\usepackage[normalem]{ulem}

\begin{document}

\articletype{paper} 

\title{Th under pressure: effects of electronic correlation on superconductivity}

\author{Alberto Gonz\'alez-Manzano$^1$, Rolf Heid$^2$\orcid{0000-0002-2144-1417} and 
Omar De la Pe\~na-Seaman$^{1,*}$\orcid{0000-0001-6590-3807}}

\affil{$^1$Instituto de F\'isica ``Ing. Luis Rivera Terrazas'', Benem\'erita 
         Universidad Aut\'onoma de Puebla, Av. San Claudio \& Blvd. 18 Sur, 
				 Ciudad Universitaria, C.P. 72570, Puebla, Puebla, M\'exico}

\affil{$^2$Institut f\"{u}r QuantenMaterialien und Technologien, 
         Karlsruher Institut f\"{u}r Technologie (KIT), D-76021 Karlsruhe, Germany}

\affil{$^*$Author to whom any correspondence should be addressed.}

\email{omar.seaman@correo.buap.mx}

\keywords{$\mbox{DFT}+U$, electron-phonon coupling, superconductivity}

\begin{abstract}

The structural, electronic, lattice dynamical, electron-phonon coupling and 
superconducting properties of thorium under applied pressure have been 
investigated within the framework of density functional perturbation theory. 
Spin-orbit coupling and electron-electron correlation effects, implemented 
through the DFT$+U$ approach, were included in the calculations of all relevant
quantities. Although these effects are subtle, their inclusion generally 
improves the agreement with experimental structural properties when moderate 
correlation strengths in the range of $U=1-2$~eV are considered. 
The observed reduction in the superconducting critical temperature ($T_c$) with 
increasing pressure can be explained by a decrease in the density of states at 
the Fermi level ($N(E_F)$), as well as by a hardening of the phonon spectrum, 
which in turn leads to a reduction in the electron-phonon coupling parameter 
($\lambda$). When electronic correlations are included, $\lambda$ and $T_c$ 
increase primarily due to enhanced electron-phonon matrix elements, which 
improves the agreement with the experimentally observed pressure dependence 
of $T_c$. These results suggest that subtle electron-electron correlation 
effects improve the quantitative description of the superconducting properties 
of thorium under pressure. 

\end{abstract}

\section{Introduction} 

The actinides family has been the subject of numerous studies due to its 
intriguing behavior and complex interactions, which arise mainly from the 
presence of itinerant $f$ electrons, as well as from the large nuclear mass 
that induces significant relativistic effects. These particular characteristics 
pose substantial challenges to the investigation of their electronic, lattice 
dynamical, and superconducting properties, especially under external 
modifications such as doping or applied pressure. %
%
In particular, Thorium (Th) has been extensively studied, among other reasons, 
because of its structural transition from a face-centered cubic (fcc) phase at 
ambient pressure to a body-centered tetragonal (bct) phase as a function of 
pressure \cite{vohra,soder95,soder98,bouch06,hu,bouch11}. Experimentally, this 
transition was found to occur at an applied pressure of approximately $63$~GPa 
\cite{vohra}. Theoretically, transition pressures ranging from $45$~GPa 
\cite{soder95,soder98} to $70$~GPa \cite{hu} and $75$~GPa \cite{bouch06} have 
been predicted, describing a continuous transformation along the Bain path 
\cite{soder98}. This transition has also been identified through the analysis 
of the elastic constants as a function of pressure \cite{bouch11}. \\

The electronic structure of Th is dominated by $6d$ electrons at the Fermi 
level ($E_F$), with smaller contributions from $s$ and $p$ states and an 
incipient participation of $5f$ states 
\cite{skriver,soder95,soder98,oseaman16}. As pressure increases, both band 
broadening and downward shift of the $5f$ bands toward lower energies occur, 
bringing them closer to $E_F$. As a consequence, the occupation numbers of the 
$5f$ states increases \cite{soder95,soder98,skriver}. This behavior has been 
associated with the observed fcc$\to$bct phase transition. %
%
Because of the contribution of $5f$ states near $E_F$ in actinides elements, 
electron-electron correlation effects have been extensively investigated in 
systems such as Pu, Am, and some actinides oxides, including UO$_2$ 
\cite{herbst,soder10,lukoya}, through the implementation of the DFT$+ U$ 
approach \cite{licht,anisi}. Significant modifications in both electronic 
structure and magnetic ordering have been reported, mainly because this method 
captures the correlated nature of the $5f$ states, enhancing their orbital 
moment. In Th, the contribution of $5f$ states at $E_F$ increases with applied 
pressure. It has been found that the inclusion of electron-electron correlation 
effects leads to a pressure-induced band broadening accompanied by a smearing 
of the $5f$ band splitting \cite{lukoya}. \\

The pressure dependence of the lattice dynamics of Th has also been 
investigated, although only from a theoretical perspective. A continuous 
hardening of the phonon frequencies is observed with increasing pressure 
\cite{bouch06,hu}, which is directly related to the contraction of the unit 
cell. Superconductivity has also been observed in Th, with a superconducting 
critical temperature ($T_c$) at ambient pressure of approximately $1.4$~K 
\cite{decker,grive14}, together with its evolution under applied pressure 
\cite{palmy,fertig,grive07}. $T_c$ decreases markedly as pressure increases; 
however, the different sets of experimental data do not display a common trend.
Some theoretical attempts have been made to reproduce and explain the pressure 
dependence of $T_c$ \cite{mahalin,palani}, although without definitive success. 
In particular, an increase in $T_c$ for pressures between $15$~GPa and $20$~GPa 
has been predicted, in clear disagreement with the experimental observations. 
Consequently, the mechanisms governing the evolution of the superconducting 
critical temperature of Th under pressure remain an open question. \\

Therefore, in this work we present a comprehensive study of the effects of 
electron-electron correlation, treated within the DFT$+U$ framework 
\cite{anisi}, on the structural, electronic, lattice dynamical, electron-phonon 
(e-ph), and superconducting properties of Th-fcc as a function of applied 
pressure within the framework of density functional theory (DFT) 
\cite{hohen,kohn}. The equation of state (EOS) and electronic structure are 
obtained using DFT calculations, whereas the lattice dynamics are investigated 
within the density functional perturbation theory (DFPT) formalism 
\cite{louie,baron}. Electron-phonon coupling properties, including the 
Eliashberg spectral function $\alpha^{2}F(\omega)$ and the e-ph coupling 
constant $\lambda$, are calculated at different pressures using the 
strong-coupling Eliashberg formalism \cite{eliash}. The superconducting 
critical temperature $T_c$ is determined by solving the linearized Eliashberg 
gap equations in the isotropic limit \cite{eliash,marsi} for several applied 
pressure values.%

The remainder of this paper is organized as follows. Section 2 describes the 
computational methodology. The results for the EOS and electronic properties 
are presented in Sections 3.1 and 3.2, respectively. The lattice dynamics, 
electron-phonon coupling, and superconducting properties are discussed in 
Section 3.3. Finally, the main conclusions are summarized in Section 4.

\section{Methodology}
First-principles calculations were performed within the framework of density 
functional theory (DFT) \cite{hohen,kohn} using the mixed-based pseudopotential 
method (MBPP) \cite{mbpp}. The exchange-correlation effects were described 
using the generalized gradient approximation of Perdew, Burke, and Ernzerhof 
(GGA-PBE) \cite{perdw}. A norm-conserving pseudopotential for Th was generated 
following the Vanderbilt scheme \cite{vand}, including partial core corrections 
and treating the $5d$ semicore states explicitly as valence states. Local 
functions of $d$ and $f$ type were supplemented by plane waves with a 
kinetic-energy cutoff of $28$~Ry. Brillouin-zone integrations were performed 
using the Monkhorst-Pack special $k$-point scheme with a Gaussian smearing of 
$0.1$~eV and a $16 \times 16 \times 16$ $k$-point grid for the structural 
optimization, while for the electronic-structure calculations a grid of 
$32 \times 32 \times 32$ was implemented. \\

Lattice-dynamical properties, including phonon dispersions and phonon density 
of states, were calculated within density functional perturbation theory (DFPT) 
\cite{louie,baron}, as implemented in the MBPP code \cite{heid2}. Spin-orbit 
coupling (SOC) \cite{pbSOC,pbSOC2} was consistently included in the 
calculations of both ground-state and perturbative quantities. 
Electron-electron correlation effects for $f$ electrons were treated within the 
$\mbox{DFT}+U$ framework \cite{licht,anisi}. Specifically, we kept the Hund 
exchange parameter fixed at $J=0.41$~eV \cite{lukoya} while varying the Coulomb 
parameter $U$ to explore different values of the effective Hubbard interaction 
$U_{\mbox{eff}}=U-J$. For the double-counting correction, we have used 
the fully-localized limit (FLL) scheme \cite{licht,anisi2}. For simplicity, 
throughout the remainder of this work, $U_{\mbox{eff}}$ will be referred to 
simply as $U$. 

Phonon dispersions were obtained through standard Fourier interpolation of 
dynamical matrices calculated on a $8 \times 8 \times 8$ $q$-point mesh, using 
a $16 \times 16 \times 16$ $k$-point grid for Brillouin-zone sampling. The 
calculation of e-ph coupling matrix elements required a denser 
$32 \times 32 \times 32$ $k$-point mesh to achieve satisfactory convergence of 
the Brillouin-zone integrations.\\

The Eliashberg spectral function is calculated from the phonon dispersion 
relations and the e-ph matrix elements as

\begin{equation}
\alpha^2F(\omega)=\frac{1}{\hbar N_s(E_F)}\sum_{{\bf q}\eta}
\sum_{{\bf k}\nu \nu'}
\left|  g^{{\bf q}\eta}_{{\bf k}+{\bf q}\nu',{\bf k}\nu} \right|^2
\delta(\epsilon_{{\bf k}\nu}-E_F)\delta(\epsilon_{{\bf k}+{\bf q}\nu'}-E_F)
\delta(\omega-\omega_{{\bf q}\eta}),
\end{equation}

\noindent
where $N_s(E_F)$ is the electronic density of states at the Fermi level 
(per atom and spin), $\epsilon_{{\bf k}\nu}$ denotes the one-electron band 
energies corresponding to momentum ${\bf k}$ and band index $\nu$, and 
$\omega_{{\bf q}\eta}$ represents the frequency of the phonon mode 
characterized by wave vector ${\bf q}$ and branch index $\eta$. 
$g^{{\bf q}\eta}_{{\bf k}+{\bf q}\nu',{\bf k}\nu}$ is the e-ph coupling matrix 
element describing the scattering of an electron from the Bloch state 
${\bf k}\nu$ to the state ${\bf k}+{\bf q}\nu'$ mediated by a phonon 
${\bf q}\eta$, 

\begin{equation}
g^{{\bf q}\eta}_{{\bf k}+{\bf q}\nu',{\bf k}\nu}= \sqrt{\frac{\hbar}
{2\omega_{{\bf q}\eta}}}\sum_{{\kappa a}}\frac{1}{\sqrt{M_{\kappa}}}
\chi^{{\bf q}\eta}_{\kappa a}\left\langle {\bf k}+{\bf q}\nu' \left|  
\delta^{{\bf q}}_{\kappa a} V \right| {\bf k}\nu \right\rangle,
\end{equation}

\noindent
where $M_{\kappa}$ is the mass of the $\kappa$th atom in the unit cell and 
$\chi^{{\bf q}\eta}_{\kappa a}$ denotes the normalized eigenvector of the 
phonon mode ${\bf q}\eta$. The term $\delta^{{\bf q}}_{\kappa a} V$ represents 
the first-order variation of the crystal potential with respect to the 
displacement of the $\kappa$-th atom along the direction $a$. The isotropic 
e-ph coupling constant, $\lambda$, is related to the Eliashberg function 
through

\begin{equation}
\lambda = 2\int_0^\infty \frac{d\omega}{\omega}\alpha^2F(\omega),
\end{equation}

\noindent
while the logarithmic average phonon frequency ($\omega_{\mbox{log}}$), another 
useful integrated quantity, is defined by

\begin{equation}
\omega_{\mbox{log}} = \mbox{exp}\left(\frac{2}{\lambda}\int_0^\infty d\omega
\frac{\ln{(\omega)}}{\omega}\alpha^2F(\omega)\right).
\end{equation}

\noindent
Finally, the obtained $\alpha^2F(\omega)$ are used to estimates the critical 
temperature, $T_c$, by solving numerically the linearized Eliashberg gap 
equations\cite{eliash,marsi}.

\section{Results and Discussion}

\subsection{Structural properties}

\begin{figure} 
\begin{center}
\includegraphics[trim = 0mm 300mm 0mm 5mm, clip, width=0.90 \textwidth]{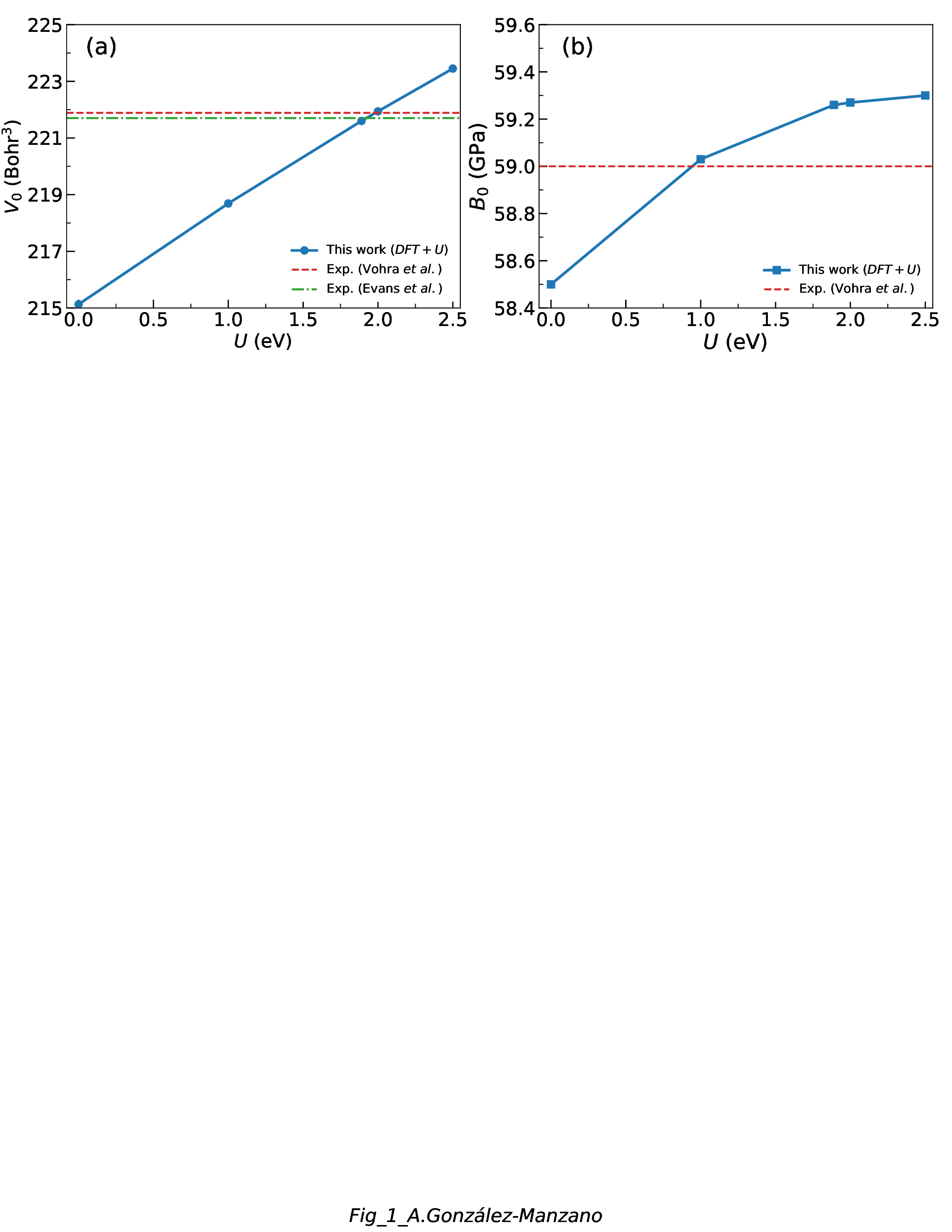}
\caption{Evolution of the calculated (a) ground-state volume ($V_0$) and (b) 
bulk modulus ($B_0$) as a function of the Hubbard parameter $U$ for Th-fcc at 
ambient pressure. Experimental values are indicated by horizontal lines 
\cite{vohra,evans}.} 
\label{fig01}
\end{center}
\end{figure}

The fcc crystal structure of Th was optimized by including SOC effects and 
considering different values of the effective Hubbard-correlation parameter 
$U$. The calculated ground-state volume ($V_0$) and bulk modulus ($B_0$) are 
presented in Figure~\ref{fig01}. 

From the obtained results, it is evident that the agreement with experimental 
data improves as $U$ approaches the values previously reported in literature by 
Herbst \textit{et al.} ($\sim 2$~eV) \cite{herbst} and Lukoyanov 
\textit{et al.} ($\sim 1.89$~eV) \cite{lukoya}. This improvement is 
particularly noticeable for $V_0$, whereas the best agreement for $B_0$ is for 
$U=1$~eV. It is worth noting that the difference in $B_0$ between the $U=1$~eV 
and $U=2$~eV cases is only approximately $0.5$\%. \\

\begin{figure} 
\begin{center}
\includegraphics[trim = 0mm 235mm 0mm 15mm, clip, width=0.70 \textwidth]{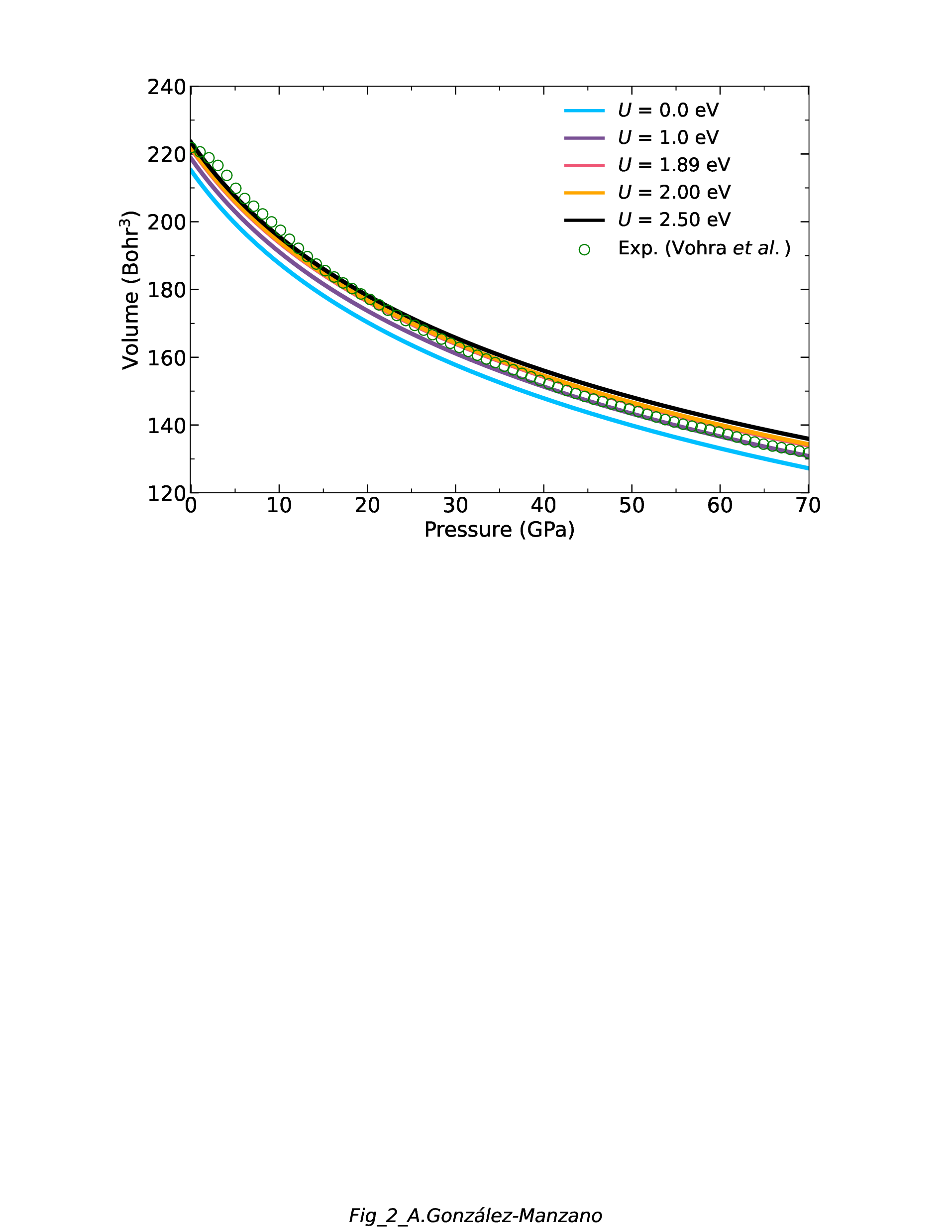}
\caption{Pressure-volume ($pV$) EOS for Th-fcc for the different $U$ values 
considered in this work, together with the experimental data from Ref.~\cite{vohra}.} 
\label{fig02}
\end{center}
\end{figure}

From the structural optimization ($E-V$ data), the pressure-volume ($p-V$) 
EOS was constructed for each value of $U$ and compared with available 
experimental data \cite{vohra}, as shown in Figure~\ref{fig02}. Similar to the 
behavior observed for the ground-state structural properties, the agreement 
with experiment improves as $U$ increases. These results suggest that the 
inclusion of moderate electron-electron correlation effects help to improve 
the description of the structural properties of the system. 

\subsection{Electronic properties}

\begin{figure} 
\begin{center}
\includegraphics[trim = 0mm 370mm 0mm 0mm, clip, width=0.92 \textwidth]{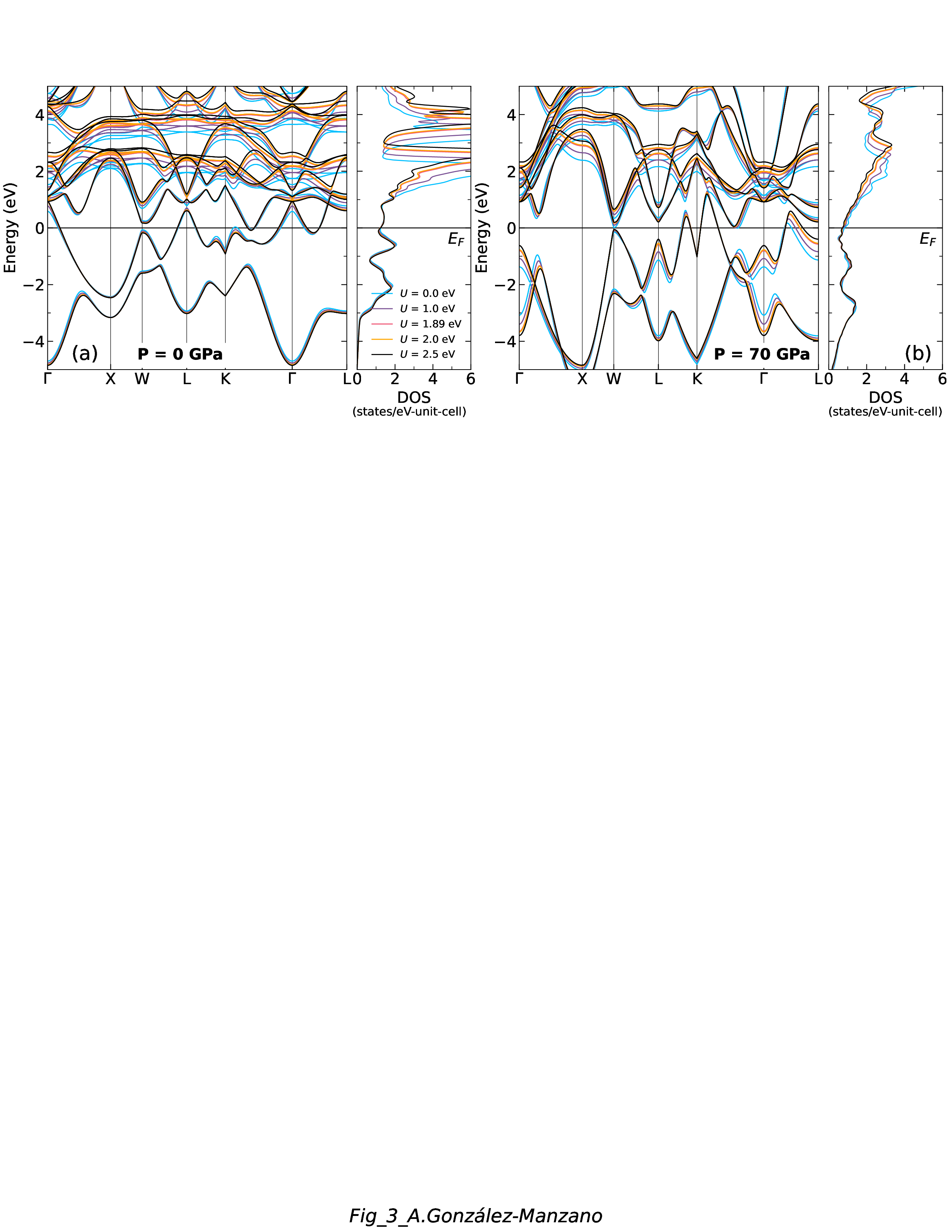}
\caption{Electronic band structure and density of states (DOS) of Th-fcc for 
(a) $p=0$~GPa and (b) $p=70$~GPa, calculated for different values of the 
Hubbard parameter $U$.} 
\label{fig03}
\end{center}
\end{figure}

The electronic band structure and the density of states (DOS) were calculated 
for different values of applied pressure up to $70$~GPa, and for several values 
of the $U$ parameter. The results for the ambient-pressure ($0$~GPa) and 
$70$~GPa cases are presented in Figure~\ref{fig03}. %

For Th-fcc at ambient pressure, the states in the vicinity of the Fermi level 
($E_F$) are predominantly of $d$ character, with a smaller contribution from 
$f$ states and only a minor participation of $s$ and $p$ 
\cite{oseaman16,oseaman17}. As pressure increases, this trend gradually 
changes, with the $d-$ and $f-$derived states contributing almost equally to 
$E_F$ for pressures above approximately $20$~GPa. 

Additional effects of pressure on the electronic structure include an increase 
in the electronic bandwidth and a reduction of the density of states at the 
Fermi level ($N(E_F)$). Both effects can be understood as a consequence of the 
reduced interatomic distances accompanying unit-cell compression, which 
enhance orbital overlap and broaden the corresponding energy bands.

Concerning electron-electron correlation effects, the influence of $U$ is found 
to be strongest in the energy region where the $f$ states dominate the 
electronic structure (approximately $1$~eV above $E_F$ and beyond for 
$p=0$~GPa; see Figure~\ref{fig03}(a)), whereas its effect near $E_F$ is 
comparatively small. As pressure increases, however, correlation effects become 
increasingly noticeable at the Fermi level, particularly along the $\Gamma-L$ 
direction and in the vicinity of the $W$ high-symmetry point of the band 
structure, as illustrated in Figure~\ref{fig03}(b) for $p=70$~GPa. 

\begin{figure} 
\begin{center}
\includegraphics[trim = 0mm 245mm 0mm 5mm, clip, width=0.80 \textwidth]{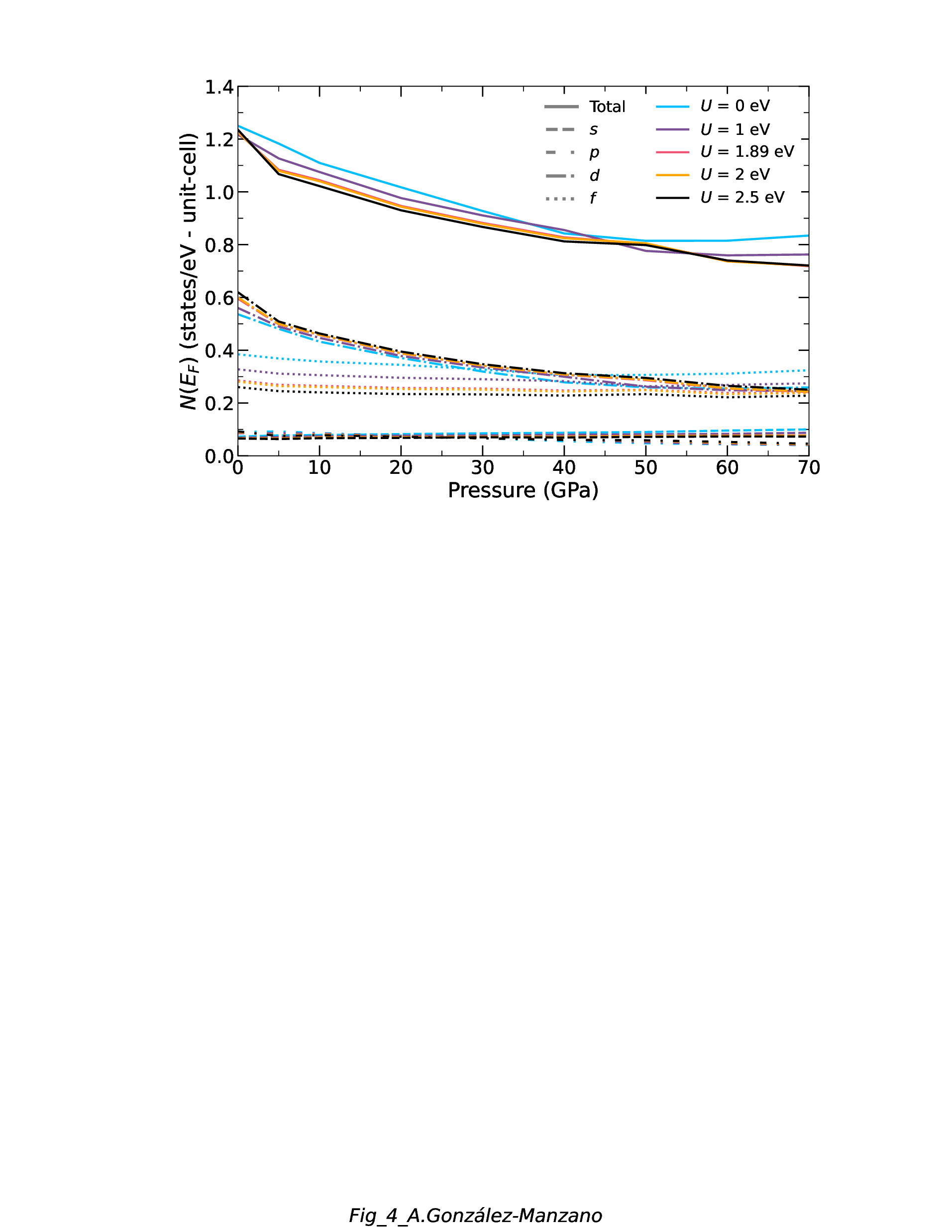}
\caption{Evolution of the density of states at the Fermi level, $N(E_F)$, and 
its orbital contributions as a function of pressure for the different $U$ 
values considered in this work.} 
\label{fig04}
\end{center}
\end{figure}

The evolution of $N(E_F)$ and its orbital decomposition as functions of 
pressure and $U$ is shown in Figure~\ref{fig04}. As discussed above, $N(E_F)$ 
decreases monotonically with increasing pressure. Among the different orbital 
contributions, the $f$ states exhibit the strongest sensitivity to 
electron-electron correlation effects. Furthermore, increasing $U$ produces a 
slight reduction in $N(E_F)$, a behavior that is expected to influence the 
superconducting properties, as discussed in the following section.

\subsection{Lattice dynamics, electron-phonon coupling and superconducting properties}

\begin{figure} 
\begin{center}
\includegraphics[trim = 0mm 370mm 0mm 5mm, clip, width=0.92 \textwidth]{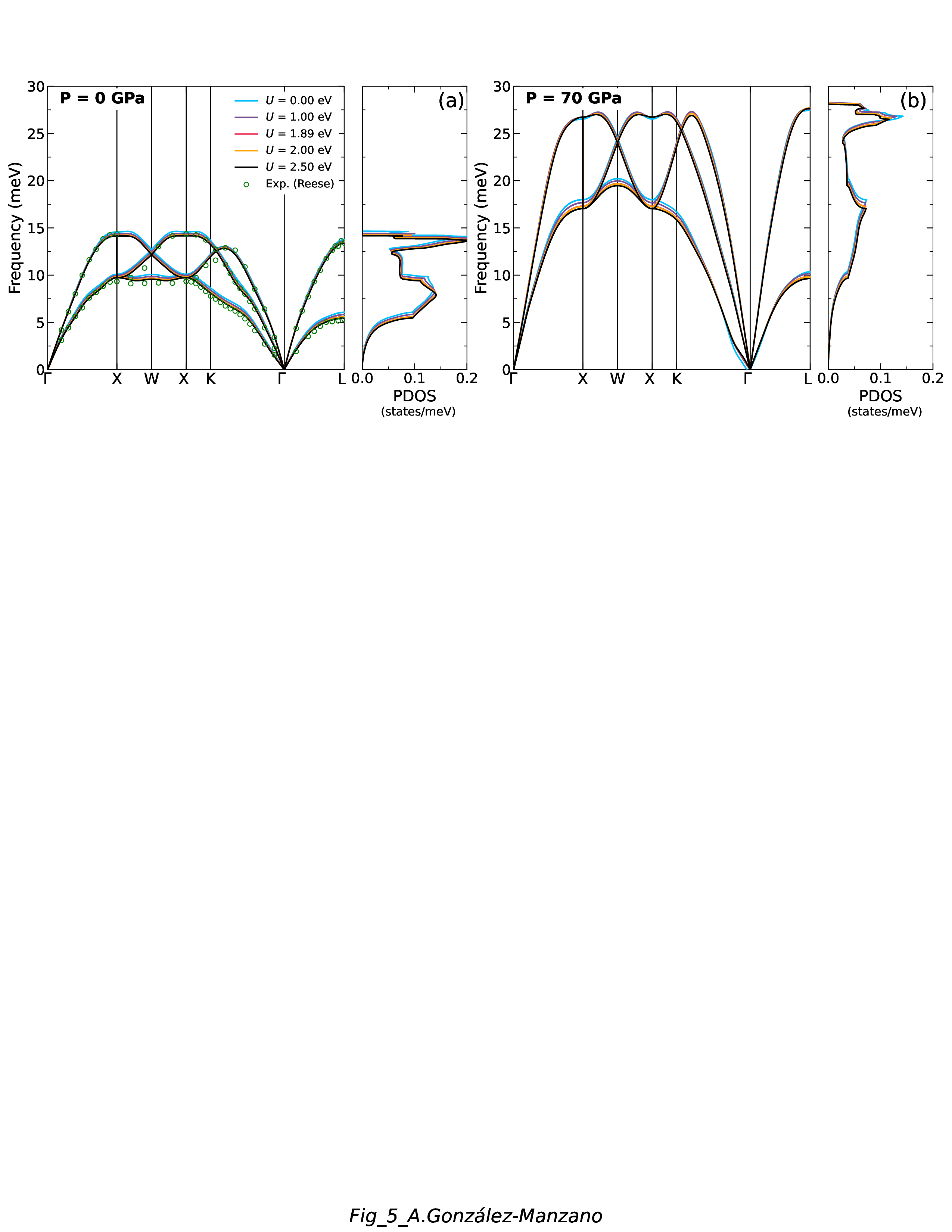}
\caption{Phonon dispersion relations and phonon density of states (PDOS) for 
(a) $p=0$~GPa and (b) for $p=70$~GPa. Several values of the $U$ parameter are 
considered in each case. Experimental data for $p=0$~GPa \cite{reese} are 
included for comparison.} 
\label{fig05}
\end{center}
\end{figure}

The phonon dispersion relations and phonon density of states (PDOS) were 
calculated over the same range of applied pressures and electron-electron 
correlation strengths discussed in the previous sections (see 
Figure~\ref{fig05}). Overall, our calculations for Th-fcc at ambient pressure 
and $U=0$~eV show very good agreement with the available experimental data 
\cite{reese}. As $U$ increases, a subtle but systematic phonon softening is 
observed, accompanied by a slight improvement in the agreement with the 
experiment, particularly for the acoustic phonon branches. Upon the application 
of pressure, the phonon frequencies increase significantly, reaching values 
almost twice those obtained at ambient pressure for $p=70$~GPa. This behavior 
is a direct consequence of the volume contraction induced by pressure. The same 
qualitative dependence on $U$, as described above for ambient pressure, is 
preserved throughout the entire pressure range considered.

\begin{figure} 
\begin{center}
\includegraphics[trim = 0mm 400mm 0mm 5mm, clip, width=0.92 \textwidth]{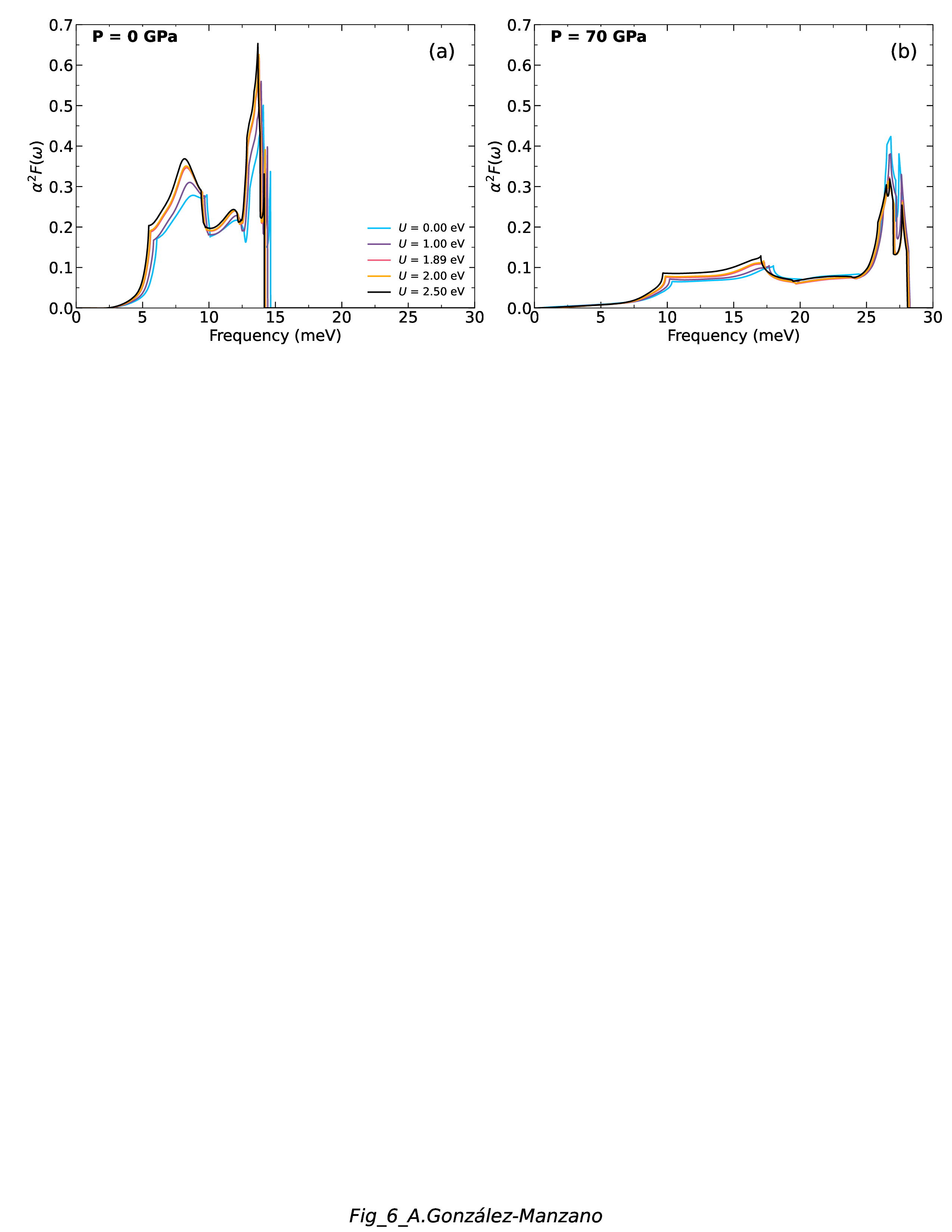}
\caption{Eliashberg spectral function $\alpha^2F(\omega)$ for (a) for $p=0$~GPa 
and (b) $p=70$~GPa. In both panels, results for the complete range of $U$ 
values considered in this work are shown.} 
\label{fig06}
\end{center}
\end{figure}

The quantities obtained from the DFPT calculations allow a straightforward  
evaluation of the microscopic e-ph interaction, which serves as the fundamental 
input for the calculation of the Eliashberg spectral function, 
$\alpha^2F(\omega)$. The corresponding results are shown in Figure~\ref{fig06} 
for the lowest and the highest pressures considered, together with the complete 
range of $U$ values investigated. 

\begin{figure} 
\begin{center}
\includegraphics[trim = 0mm 400mm 0mm 5mm, clip, width=0.92 \textwidth]{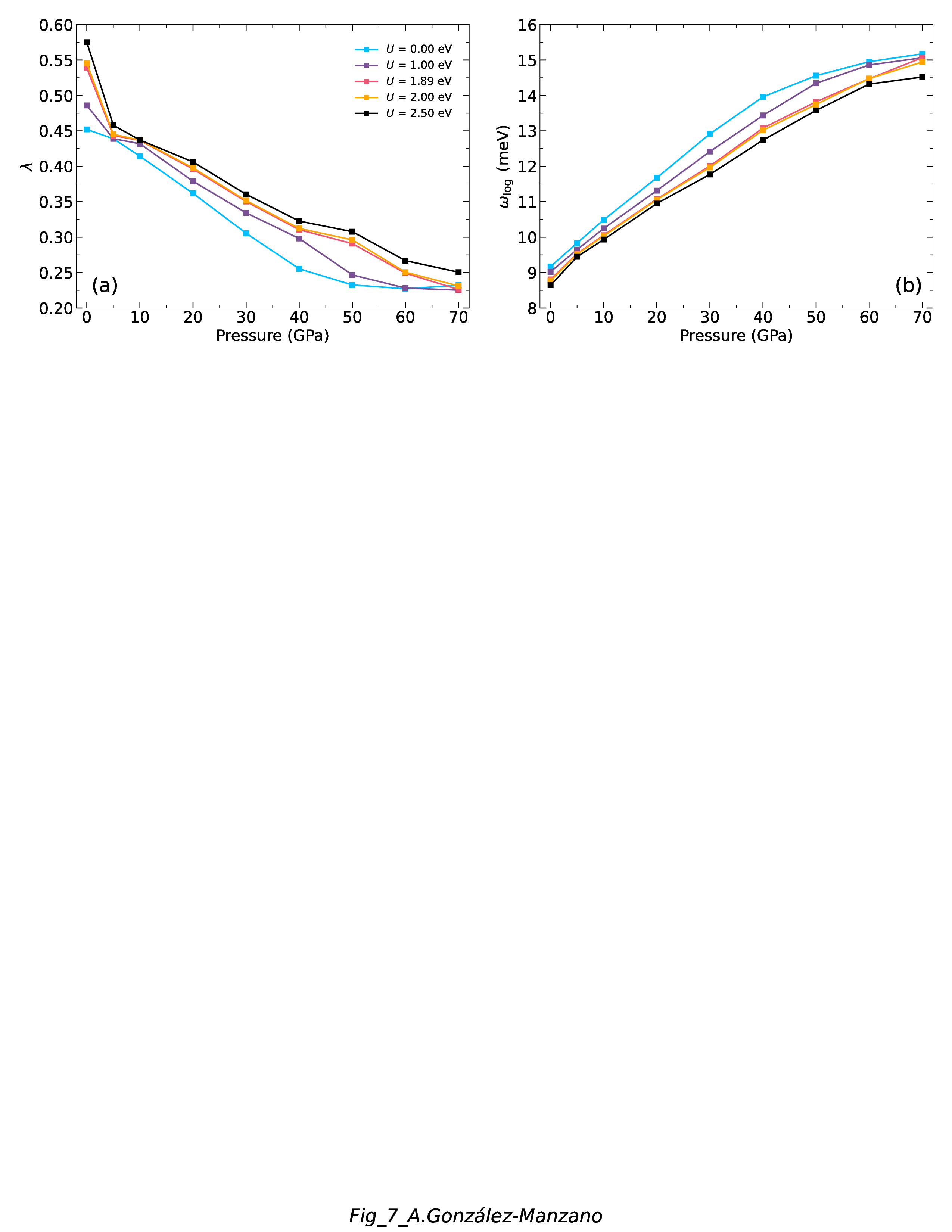}
\caption{Evolution of (a) the electron-phonon coupling constant ($\lambda$) and 
(b) the logarithmic average phonon frequency ($\omega_{\mbox{log}}$) as 
functions of applied pressure for the complete range of $U$ values considered 
in this study.} 
\label{fig07}
\end{center}
\end{figure}

As pressure increases, the Eliashberg spectrum becomes broader and flatter, 
leading to a reduction of the overall electron-phonon coupling strength. This 
behavior arises mainly from two factors: $(i)$ the decrease in $N(E_F)$ (see 
Figure~\ref{fig04}), and $(ii)$ the pronounced hardening of the phonon spectrum 
discussed above. In contrast, increasing $U$ for fixed pressure leads to an 
enhancement of $\alpha^2F(\omega)$. This is particular evident for the acoustic 
low-frequency region, which lies between $5$ and $10$~meV for the case without 
applied pressure (Figure~\ref{fig06}(a)), and can be traced back to the 
transversal phonon branches along the $\Gamma-K$ and $\Gamma-X$ high-symmetry 
paths. Because increasing $U$ results in a reduction of $N(E_F)$, the increase 
of $\alpha^2F(\omega)$ must originate from an increase in the electron-phonon 
coupling matrix elements. Effectively, this lead to an enhanced $\lambda$ 
(see Figure~\ref{fig07}(a)) with increasing $U$.
These results indicate that while the electronic-structure and lattice dynamics 
modifications directly impact the superconducting pairing strength under 
pressure, the e-ph coupling matrix elements are the dominant driver of an 
enhanced coupling induced by electron-electron correlations at fixed pressure. 

The evolution of the electron-phonon coupling constant, $\lambda$, and the 
logarithmic average phonon frequency, $\omega_{\mbox{log}}$, as functions of 
pressure is presented in Figure~\ref{fig07} for the entire range of $U$ values 
analyzed. In general, $\lambda$ decreases markedly with increasing pressure 
while it increases as a function of $U$, reflecting the behavior already 
observed in the Eliashberg spectra. Conversely, $\omega_{\mbox{log}}$ increases 
with pressure as a consequence of phonon hardening, whereas a slight decrease 
is found with increasing $U$. Therefore, the trends observed in 
$\omega_{\mbox{log}}$ provide a concise summary of the pressure- and 
correlation-induced modifications of the phonon spectrum.

\begin{figure} 
\begin{center}
\includegraphics[trim = 0mm 375mm 0mm 15mm, clip, width=0.92 \textwidth]{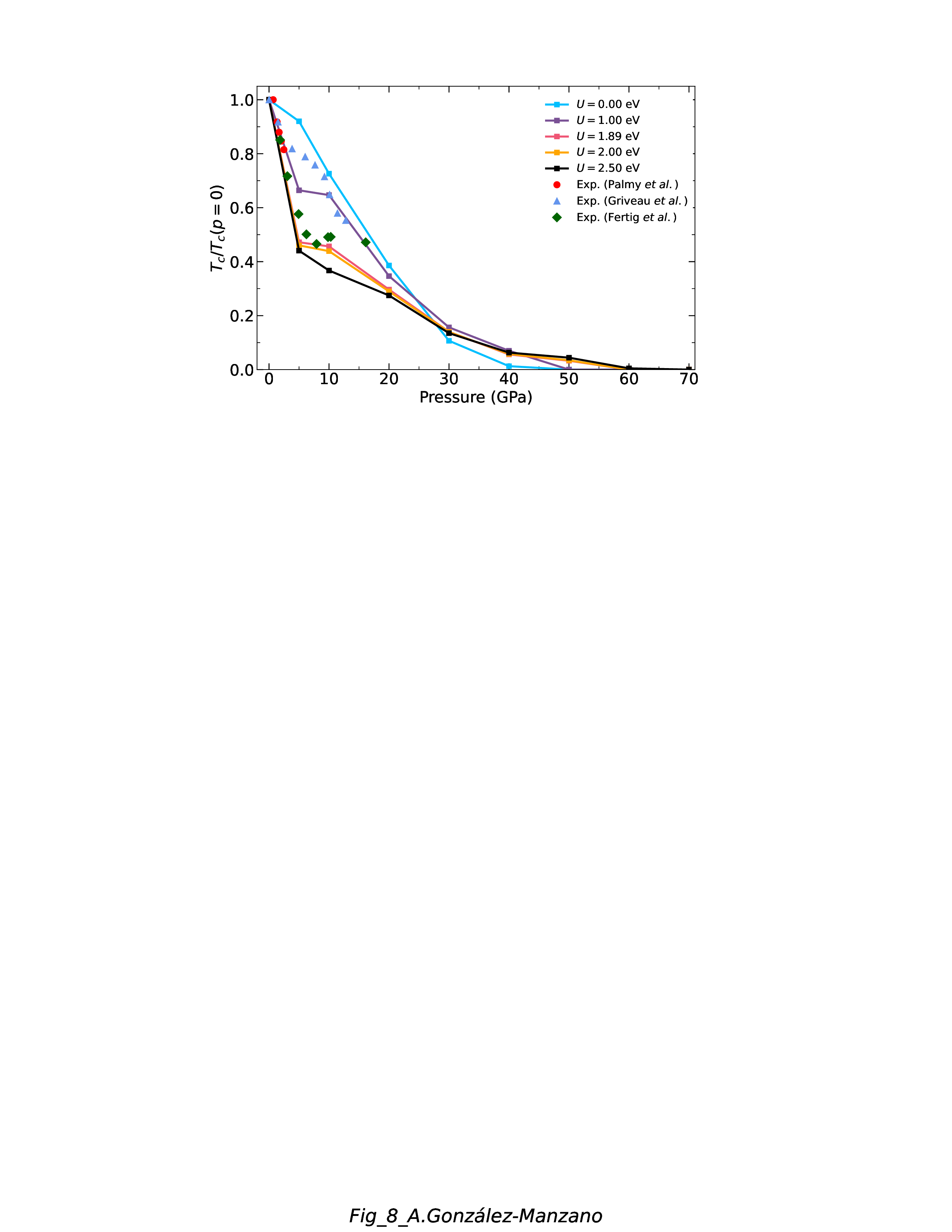}
\caption{Normalized superconducting critical temperature $T_c(p)/T_c(p=0)$ as 
a function of applied pressure for the complete range of $U$ values considered. 
Available experimental data \cite{palmy,grive07,fertig} are included for 
comparison.} 
\label{fig08}
\end{center}
\end{figure}

The pressure dependence of the superconducting critical temperature was 
calculated by solving the isotropic Eliashberg gap equations 
\cite{eliash,marsi} with the calculated $\alpha^2F(\omega)$ functions and 
$\mu^*=0.1$ for all cases. The calculated $T_c(p)$ normalized relative to 
$T_c(p=0)$, is shown in Figure~\ref{fig08}. The $T_c(p)/T_c(p=0)$ ratio 
decreases monotonically with increasing pressure, closely mirroring the 
behavior of $\lambda$. We note that although $T_c$ increases with $U$ for fixed 
pressure, the ratio shown in Figure~\ref{fig08} exhibits the opposite trend 
because of the large $U$-dependence of $T_c$ for $p=0$~GPa.
Interestingly, the agreement between the calculated and experimental pressure 
dependence of $T_c$ \cite{palmy,grive07,fertig} improves as $U$ increases. In 
particular, the experimental data are best reproduced for values of $U$ between 
$1$ and $2$~eV. This finding suggest that electron-electron correlation 
effects, although relatively subtle, improve the quantitative description of 
the superconducting properties of Th-fcc under pressure.

\section{Conclusions}

In this work, the structural properties, the electronic structure, lattice 
dynamics, electron-phonon coupling, and superconducting behavior of thorium 
under pressures ranging from $0$ to $70$~GPa were systematically investigated 
within the framework of density functional perturbation theory, including 
relativistic effects and electronic correlations through the DFT$+U$ approach. 
The calculated structural properties indicate that moderate electronic 
correlation strengths ($U=1-2$~eV) yield improved agreement with available 
experimental data, suggesting that correlation effects, although relatively 
weak in this actinide metal, are not entirely negligible.
We showed that the experimentally observed reduction of the superconducting 
critical temperature as pressure increases originates from a combined effect 
of the decrease in the density of states at the Fermi level and a hardening of 
the phonon spectrum. As a result, both factors contribute to the suppression 
of the electron-phonon coupling strength. 
When electronic correlations are taken into account, a slight softening of the 
phonon spectrum as well as a reduction of $N(E_F)$ is found at fixed pressure. 
Yet, the overall coupling constant $\lambda$ increases due to the enhanced 
electron-phonon coupling matrix elements.
These effects significantly improve the description of the pressure dependence 
of the superconducting critical temperature, demonstrating that even subtle 
electron-electron correlation effects can have a measurable impact on 
superconductivity through their influence on both the electronic and 
vibrational degrees of freedom, as well as on the e-ph coupling matrix 
elements.
These findings highlight the relevance of electronic-correlation effects beyond 
conventional density functional theory in studies of the actinides family and 
provide a valuable reference for further investigations of pressure-induced 
phenomena in related $f$-electron systems.

\ack{%
This research was partially supported by Vicerrector\'ia de Investigaci\'on y 
Estudios de Posgrado (VIEP), Benem\'erita Universidad Aut\'onoma de Puebla 
(BUAP) under Grant No. 100517450-VIEP2026.
One of the authors (A.G.M.) gratefully acknowledges financial support from 
the Secretar\'ia de Ciencia, Humanidades, Tecnolog\'ia e Innovaci\'on (Secihti, 
M\'exico) and VIEP.%
}


\roles{
A. Gonz\'alez-Manzano
Formal analysis (equal), Investigation (equal),
Methodology (equal), Software (equal),
Visualization (equal), Writing – original draft (equal)
R Heid
Methodology (equal), Software (equal), Validation (equal),
Writing – review \& editing (equal)
O De la Pe\~na-Seaman
Conceptualization (lead), Data curation (lead), Funding
acquisition (lead), Project administration (lead),
Resources (equal), Supervision (lead), Writing – original
draft (equal), Writing – review \& editing (lead)
}

\data{%
All data that support the findings of this study are included
within the article (and any supplementary files).%
}


\bibliography{th_pressure_biblio}

\end{document}